\documentclass[conference,10pt]{IEEEtran}

\usepackage[T1]{fontenc}
\usepackage[utf8]{inputenc}
\usepackage{cite}
\usepackage{amsmath,amssymb}
\usepackage{graphicx}
\usepackage{textcomp}
\usepackage{booktabs}
\usepackage{array}
\usepackage{adjustbox}
\usepackage{fancyvrb}
\usepackage{xcolor}
\usepackage{tikz}
\usepackage{pgfplots}
\pgfplotsset{compat=1.18}
\usepackage[hyphens]{url}
\definecolor{solverCD}{RGB}{31,119,180}
\definecolor{solverLBFGS}{RGB}{255,127,14}
\definecolor{solverSK}{RGB}{44,160,44}
\definecolor{solverLT}{RGB}{214,39,40}

\pgfplotsset{
  every axis/.append style={
    font=\footnotesize,
    tick label style={font=\scriptsize},
    label style={font=\footnotesize},
    legend style={font=\scriptsize},
    grid style={dashed,gray!30}
  }
}

\title{Comparative Analysis of Large-Scale SVM Solvers:\\
Convergence, Resource Consumption, and Energy Footprint}

\author{\IEEEauthorblockN{Mamadou SOW}
\IEEEauthorblockA{\textit{University Sorbonne Paris Nord} \\
\textit{LIPN, CNRS-UMR7030}\\
Villetaneuse, France\\
mamadou.sow@lipn.univ-paris13.fr}
\and
\IEEEauthorblockN{Christophe C\'ERIN}
\IEEEauthorblockA{\textit{University Sorbonne Paris Nord} \\
\textit{LIPN, CNRS-UMR7030}\\
\textit{INRIA DATAMOVE}\\
Paris/Grenoble, France \\ 
christophe.cerin@lipn.univ-paris13.fr}}

\begin{document}
\maketitle

\begin{abstract}
We present a comparative experimental study of four optimisation solvers
applied to binary classification using linear Support Vector Machines (SVMs)
without intercept: dual Coordinate Descent (CD), the quasi-Newton method
L-BFGS-B, the liblinear solver from scikit-learn, and the lightning solver.
Experiments are conducted on six datasets -- two derived from real
CO\textsubscript{2}/temperature sensor measurements, two synthetically
simulated, one extracted from the libsvm repository (news20.binary), and
their normalised variants -- using the reproducible benchmarking framework
benchopt. Beyond classical convergence metrics (objective function value,
accuracy), each execution is instrumented with a resource monitor measuring
RAM consumption, CPU percentage, estimated energy (in Joules and kWh), and
network traffic (packets and bytes). Our results show that CD and sklearn
converge with an energy footprint up to 25$\times$ lower than L-BFGS-B on
high-dimensional data, that lightning exhibits the highest per-iteration
convergence speed on dense data, and that StandardScaler preprocessing
significantly accelerates convergence for all solvers. We further situate
these findings within the broader benchmarking landscape, drawing on COCO,
MLPerf, Nevergrad, FitBenchmarking, and recent work on hyperparameter
deception.
\end{abstract}


\section{Introduction}\label{sec:introduction}

\IEEEPARstart{S}{upport} Vector Machines (SVMs) remain among the most widely used supervised machine learning classifiers, notably due to their theoretical robustness and generalisation guarantees~\cite{Vapnik1995}. In the context of linear binary classification without intercept, the primal SVM problem is formalized according to Equation \ref{eq:primal}.

\begin{equation}
\begin{split}
  \min_{\boldsymbol{\beta} \in \mathbb{R}^d} \;
  & \frac{1}{2}\|\boldsymbol{\beta}\|^2 
   + C \sum_{i=1}^{n} \max\!\left(0,\; 1 - y_i \langle \boldsymbol{x}_i,
    \boldsymbol{\beta} \rangle\right)
\end{split}
\label{eq:primal}
\end{equation}

 In this equation, $\boldsymbol{x}_i \in \mathbb{R}^d$ are feature vectors, $y_i \in \{-1, +1\}$ are class labels, $\boldsymbol{\beta}$ is the weight vector, and $C > 0$ is the regularisation parameter controlling the bias-variance trade-off.

Despite the maturity of this model, the choice of solver remains critical and strongly depends on the nature of the data (dimensionality, sparsity, size), the available hardware, and constraints on energy or computation time. Much of
the existing literature compares solvers on convergence
alone~\cite{Fan2008,Hsieh2008}, neglecting system resource
consumption---RAM, CPU, energy---which is essential in embedded deployments, pay-per-use cloud environments, or under digital sobriety constraints.

This study addresses this gap by providing:
\begin{enumerate}
\item A reproducible benchmarking protocol based on
  benchopt~\cite{Moreau2022} integrating four solvers on six datasets;
\item A resource monitor dynamically measuring RAM, CPU, estimated energy, and
  network traffic at each execution;
\item A multi-criteria comparative analysis combining algorithmic convergence
  with system resource footprint;
\item A contextualisation of findings within the state-of-the-art benchmarking ecosystem for machine learning.
\end{enumerate}

\section{Background and Related Work}\label{sec:background}

\subsection{State of the Art in Optimiser and Solver Benchmarking}
\label{sec:sota}

Benchmarking optimisation algorithms requires tedious choices: which metric to use, how to handle stochastic methods, how to aggregate results across problems, and how to avoid conclusions that are artefacts of the experimental setup. Several community-driven frameworks address these issues.

\subsubsection{General-Purpose Benchmarking Frameworks}
COCO~\cite{Hansen2021} is the canonical platform for black-box optimisation.
It measures \emph{runtime} (function evaluations needed to reach a target
precision) rather than wall-clock time and collects results over a wide range
of budgets, so that no fixed budget favours fast-converging solvers. Our
benchopt curves (Section~\ref{sec:convergence}) follow the same budget-free
philosophy by recording the objective at every \texttt{stop\_val} checkpoint.
MLPerf~\cite{Mattson2020} is the industry standard for ML training and
inference at scale; its submission protocol (verifiable reference
implementations, fixed hyperparameters, hardware disclosure) inspires our
reporting of the full environment (Table~\ref{tab:hardware}) and of repeated
runs (Section~\ref{sec:reproducibility}). Nevergrad~\cite{Rapin2020} offers a
unified interface to gradient-free optimisers and benchmarks every new solver
on all existing problems, an \emph{evergreen} property that benchopt's modular
dataset/solver architecture~\cite{Moreau2022,moreau2026icmsbenchopt} shares. FitBenchmarking~\cite{Markvardsen2021}
targets nonlinear least-squares fitting with standardised problem suites and
HTML reports, and measures both accuracy and CPU time, the same
accuracy/cost tension that we observe between L-BFGS-B and CD.

\subsubsection{Optimiser Comparisons and Hyperparameter Deception}
Schmidt et al.~\cite{Schmidt2021} compared 15 deep-learning optimisers on 8
problems and found that no single optimiser dominates, which resonates with our
finding that no SVM solver dominates across all dataset types. They also show
that trying several optimisers with default hyperparameters performs about as
well as tuning a single one, which supports our recommendations in
Section~\ref{sec:recommendations}. Sivaprasad et al.~\cite{Sivaprasad2020}
showed that rankings depend critically on the tuning budget; although our
solvers have few hyperparameters (essentially $C$ and a tolerance), the ranking
of CD, sklearn, and L-BFGS-B also shifts with $C$
(Section~\ref{sec:impact_C}). Cooper et al.~\cite{Cooper2021} formalised
\emph{hyperparameter deception}: searching one hyperparameter subspace can
conclude $J \succ K$ and another $K \succ J$, and a defended variant of random
search avoids this within a bounded budget. Two values $C \in \{0.1, 1.0\}$
already reveal such changes: lightning fails to converge at $C=0.1$ on
news20.binary but is fastest per iteration at $C=1.0$ on dense data. Bell et
al.~\cite{Bell2022} extended this view with a \emph{multiverse analysis} based
on a Gaussian Process surrogate of the hyperparameter space, which we leave for
future work. Eve et al.~\cite{DBLP:journals/corr/abs-2606-12552} further show
that averaging over multiple cross-validation splits reduces benchmarking
variance and improves the reliability of rankings, a concern that also
motivates our repeated runs (Section~\ref{sec:reproducibility}). Finally, Choi
et al.~\cite{Choi2019} showed that inclusion
relationships between optimisers predict their relative performance once
hyperparameters are tuned sufficiently; likewise, liblinear's dual CD is an
optimised special case of the dual CD we implement, so sklearn should match or
outperform our CD, as observed on large sparse data.

\subsubsection{Existing SVM Solver Comparisons}
Earlier comparisons focused on LIBLINEAR~\cite{Fan2008} versus dual coordinate descent~\cite{Hsieh2008}, or on stochastic gradient
approaches~\cite{Defazio2014}; lightning~\cite{Blondel2016} introduced
accelerated dual CD variants with block updates and active coordinate
selection. None of these studies integrates fine-grained system resource metrics within a unified monitoring framework, which is the methodological contribution of the present work.

\subsection{Benchmarking Suite Tailored for Machine Learning Workflows}
\label{sec:benchsuite}

Drawing on COCO~\cite{Hansen2021}, MLPerf~\cite{Mattson2020},
benchopt~\cite{Moreau2022,moreau2026icmsbenchopt}, FitBenchmarking~\cite{Markvardsen2021}, and the
work of Cooper et al.~\cite{Cooper2021}, we describe the design principles of our suite.

\subsubsection{Problem Instances and Dataset Diversity}
Following COCO's notion of \emph{problem instances}~\cite{Hansen2021}, each
dataset is a distinct instance. We span three regimes, summarised in
Table~\ref{tab:datasets}:
\begin{itemize}
  \item \emph{Low-dimensional, small-scale} (Cluster-Raw, Cluster-SM,
    Cluster-SS): $n=512$, $d=2$; real IoT sensor data, numerically
    ill-conditioned because of feature scale differences.
  \item \emph{Moderate-scale, dense} (Simulated $300\!\times\!1000$,
    $1000\!\times\!300$): controlled synthetic data testing the $n \gg d$
    versus $d \gg n$ regimes.
  \item \emph{Very large, sparse} (news20.binary): $n=19\,996$,
    $d=1\,355\,191$; real text classification testing scalability and
    sparse-matrix handling.
\end{itemize}
A benchmark dominated by easy instances, or aggregated into a single number, risks misleading conclusions~\cite{Hansen2021}.

\subsubsection{Evaluation Protocol and Metrics}
The benchopt framework~\cite{Moreau2022} generates calls
\texttt{solver.}\allowbreak\texttt{run(}\allowbreak\texttt{stop\_}\allowbreak\texttt{val)} with increasing \texttt{stop\_val} (strategy
\texttt{Iteration}) and records the objective at each checkpoint, so that performance is assessed over the full trajectory, as in COCO. A
\emph{ResourceMonitor} samples system metrics every 50\,ms. We report the dual
objective $f(\boldsymbol{\mu})$ (primary quality measure) and held-out accuracy;
wall time $\Delta t_\text{wall}$, CPU time $\Delta t_\text{CPU}$, and the
parallelism ratio $\rho = \Delta t_\text{CPU} / \Delta t_\text{wall}$; peak RAM;
estimated energy
$E = \bar{u}_\text{CPU} \times P_\text{TDP} \times \Delta t_\text{wall}$ (a proxy for carbon footprint); and network packets (bookkeeping and caching overhead).

\subsubsection{Hyperparameter Protocol}
Following Cooper et al.~\cite{Cooper2021} and Sivaprasad et
al.~\cite{Sivaprasad2020}, we adopt a transparent protocol
(Table~\ref{tab:hp_protocol}):
\begin{enumerate}
  \item \emph{Default configuration}: library defaults plus the values of
    Table~\ref{tab:hp_protocol}, the "one-shot" budget of Schmidt et
    al.~\cite{Schmidt2021};
  \item \emph{Sensitivity sweep}: $C \in \{0.1, 1.0\}$ on all datasets, our
    analogue of the defended random search of Cooper et
    al.~\cite{Cooper2021};
  \item \emph{Preprocessing variants}: raw versus StandardScaler data are
    treated as distinct problem instances.
\end{enumerate}
Table~\ref{tab:hp_protocol} separates fixed from swept parameters, so that the
ranking changes of Section~\ref{sec:results} can be attributed to the
hyperparameters rather than to uncontrolled differences in the setup.

\begin{table}[!t]
\caption{Hyperparameter protocol: fixed settings and sweep ranges.}
\label{tab:hp_protocol}
\centering
\footnotesize
\begin{adjustbox}{max width=\columnwidth}
\begin{tabular}{@{}llll@{}}
\toprule
Parameter & Default & Sweep & Scope \\
\midrule
$C$ (regularisation) & 1.0 & $\{0.1, 1.0\}$ & All solvers \\
\texttt{n\_iter} (max. iter.) & 200 & fixed & All solvers \\
Tolerance (\texttt{tol}) & solver default & fixed & All solvers \\
Preprocessing & None & \{None, StdScaler\} & All datasets \\
\bottomrule
\end{tabular}
\end{adjustbox}
\end{table}

\subsubsection{Reproducibility Requirements}
Following MLPerf~\cite{Mattson2020} and the reproducibility checklist of Pineau
et al.~\cite{Pineau2021}, each benchopt run records the hardware and software
environment (Table~\ref{tab:hardware}), the random seed and benchopt version,
the cache metadata (\texttt{cache\_}\allowbreak\texttt{run\_}\allowbreak\texttt{list.json}, Table~XII and
Appendix~\ref{app:metadata}), and two independent repetitions with inter-run
variability (Section~\ref{sec:reproducibility}). All code, dataset loaders, and
solver definitions are available at
\url{https://github.com/madou-sow/benchmark_linear_svm_binary_classif_no_interceptsm}.

\section{Material and Methods}\label{sec:methods}

This section details the experimental setup. Table~\ref{tab:hardware} specifies the hardware and software environment, and the solvers are derived from the dual formulation in Equation~\eqref{eq:dual}. Table~\ref{tab:datasets} characterises the six datasets, and Table~\ref{tab:hp_protocol} summarises the hyperparameter protocol.

\subsection{Hardware and Software Environment}\label{sec:hardware_env}

We ran all experiments on a single laptop-class machine.
Table~\ref{tab:hardware} documents the processor, memory, operating system, and numerical libraries used. Reporting this information is not a formality: the parallelism ratios of Section~\ref{sec:resources} and the energy estimates of Table~\ref{tab:energy} depend directly on the number of logical cores and on the thermal design power of the processor, and could not be interpreted, let alone reproduced, without it.

\begin{table}[!t]
\caption{Hardware and software environment for all experiments.}
\label{tab:hardware}
\centering
\footnotesize
\begin{tabular}{@{}lp{0.64\linewidth}@{}}
\toprule
Component & Value \\
\midrule
Processor        & Intel Core i5-10210U @ 1.60\,GHz (8 logical cores, TDP\,=\,15\,W) \\
Total RAM        & 7\,GB \\
Operating System & Ubuntu 22.04 LTS, Linux kernel 6.8.0, x86\_64 \\
Python           & 3.11 (conda environment \texttt{benchopt}) \\
NumPy            & 1.26.4 \\
SciPy            & 1.17.1 \\
benchopt         & $\geq$ 1.3 \\
\bottomrule
\end{tabular}
\end{table}

\subsection{Evaluated Solvers}\label{sec:solvers}

We compared four solvers, all applied to the dual SVM problem with hinge loss.
Let $Y = \mathrm{diag}(y_1, \ldots, y_n)$ and
$\mathbf{K} = (Y\mathbf{X})(Y\mathbf{X})^\top$. The dual problem is formalized according to Equation \ref{eq:dual}.
\begin{equation}
  \max_{\boldsymbol{\mu} \in [0,C]^n} \;
  \mathbf{1}^\top \boldsymbol{\mu} - \tfrac{1}{2}\boldsymbol{\mu}^\top
  \mathbf{K}\boldsymbol{\mu},
  \label{eq:dual}
\end{equation}

The primal solution
$\boldsymbol{\beta}^*$ is given by $\sum_{i=1}^n \mu_i^* y_i \boldsymbol{x}_i$, and the gradient by $\nabla f(\boldsymbol{\mu}) = \mathbf{K}\boldsymbol{\mu} - \mathbf{1}$.

\subsubsection{CD---Dual Coordinate Descent}
Updates dual variables $\mu_j$ one at a time according to Equation \ref{eq:cd}.

\begin{equation}
\begin{split}
  \mu_j^{(t+1)} = \mathrm{clip}\!\Big(& \mu_j^{(t)}
    - \frac{1}{L_j}\nabla_j f(\boldsymbol{\mu}^{(t)}),\; 0,\; C\Big),
\end{split}
  \label{eq:cd}
\end{equation}
In this equation, $L_j = \|\boldsymbol{x}_j\|^2$ and
$\nabla_j f = (y_j \boldsymbol{x}_j)^\top \boldsymbol{w} - 1$, where
$\boldsymbol{w} = \sum_i \mu_i y_i \boldsymbol{x}_i$. Inner kernels are
JIT-compiled with Numba~\cite{Lam2015}. The per-step cost is $O(d)$ for
coordinate $j$, so a full pass over all $n$ coordinates costs $O(nd)$.

\subsubsection{L-BFGS-B}
Limited-memory quasi-Newton method with box constraints
$[0,C]^n$~\cite{Byrd1995}. At each step, it approximates the Hessian inverse
using $m$ curvature pairs. The gradient computation costs $O(nd)$ per
iteration, but each iteration makes larger steps than CD---at the cost of dense
matrix operations that trigger implicit BLAS parallelism. Implemented via
\texttt{scipy.optimize.}\allowbreak\texttt{fmin\_l\_bfgs\_b}.

\subsubsection{sklearn[liblinear]}
Wrapper around \texttt{sklearn.svm.LinearSVC}, which calls the C++ liblinear
library~\cite{Fan2008}. Also based on dual CD but with low-level
optimisations: cache-efficient data access, BLAS level-1 and level-2 routines,
and sparse-matrix specialisations. As noted by Choi et al.~\cite{Choi2019},
this solver is a more general and better-engineered version of our custom CD,
and should asymptotically match or outperform it---which we verify
experimentally.

\subsubsection{lightning}
The \emph{sklearn-contrib-lightning} library~\cite{Blondel2016} implements an
optimised primal/dual CD with block update support and active coordinate
selection strategies. Its per-iteration convergence is typically faster than
plain CD, at the cost of increased implementation complexity.

\subsection{Datasets}\label{sec:datasets}

Table~\ref{tab:datasets} summarises the six problem instances of the benchmark
with their dimensions, storage format, origin, and preprocessing. The table
illustrates the three regimes introduced in Section~\ref{sec:benchsuite}:
very low-dimensional sensor data ($d=2$), moderate-scale dense synthetic data,
and a large sparse text corpus whose dimension exceeds its number of samples by
a factor of about 68.

\begin{table*}[!t]
\caption{Datasets used in the benchmark. $n$: number of samples; $d$: number
of features; ``Sparse'': stored in CSR format.}
\label{tab:datasets}
\centering
\footnotesize
\begin{tabular}{@{}lrrlll@{}}
\toprule
Name & $n$ & $d$ & Type & Origin & Preprocessing \\
\midrule
Cluster-Raw  & 512 & 2 & Dense & CO\textsubscript{2}/T\,\textdegree C IoT CSV & None \\
Cluster-SM   & 512 & 2 & Dense & Same & StandardScaler \\
Cluster-SS   & 512 & 2 & Dense & Same & StandardScaler (variant) \\
Simul.\ $300\!\times\!1000$ & 300 & 1\,000 & Dense
  & \texttt{make\_correlated\_data} & --- \\
Simul.\ $1000\!\times\!300$ & 1\,000 & 300 & Dense
  & \texttt{make\_correlated\_data} & --- \\
news20.binary & 19\,996 & 1\,355\,191 & Sparse & libsvm repository & None \\
\bottomrule
\end{tabular}
\end{table*}

Label binarisation for the sensor data follows
$y_i = 2 \cdot \mathbb{1}[\mathrm{Cluster}_i = 1] - 1$, yielding an imbalanced
distribution (Cluster\,1 $\to$ $y=+1$, $\approx$27\%; other $\to$ $y=-1$,
$\approx$73\%).

\subsection{Benchmark Protocol}\label{sec:protocol}

The benchopt framework~\cite{Moreau2022} automatically generates a sequence of
\texttt{solver.}\allowbreak\texttt{run(}\allowbreak\texttt{stop\_}\allowbreak\texttt{val)} calls with increasing \texttt{stop\_val}
(strategy: \texttt{Iteration}), measuring the objective value at each
checkpoint. We augmented it with a \emph{ResourceMonitor} (listing in Appendix~\ref{app:monitor}) built on
\texttt{psutil} and the \texttt{resource} standard module, sampling every
$\Delta t = 50$\,ms, according to the rule in Equation \ref{estimate_cpu}.
\begin{equation}
  E_{\text{estimated}} = \bar{u}_{\text{CPU}} \times P_{\text{TDP}} \times
  \Delta t_{\text{wall}},
  \label{estimate_cpu}
\end{equation}
In this equation, $P_{\text{TDP}} = 150$\,W (typical server Xeon value used for relative comparison; the actual TDP of the i5-10210U is 15\,W, so absolute figures are overestimated by $\approx$10$\times$, but relative ratios between solvers remain fully valid). Experimental parameters are set as follows: $C \in \{0.1, 1.0\}$, \texttt{n\_iter}~$= 200$, and we made two independent repetitions.

\section{Results: Analysis and Interpretation}\label{sec:results}

This section reports the experimental results in three steps. Algorithmic
convergence is illustrated by Figures~\ref{fig:conv_sim300}
and~\ref{fig:walltime_c1} and by Tables~\ref{tab:simul} and~\ref{tab:news20}.
System resource consumption is documented by Figures~\ref{fig:ram}
and~\ref{fig:energy} and by Tables~\ref{tab:simul} and~\ref{tab:energy}.
The effect of preprocessing and the reproducibility of the measurements are
quantified in Tables~\ref{tab:preprocessing} and~\ref{tab:reproducibility}. The
complete numerical results are given in Table~XIII
(Appendix~\ref{app:full_results}), and the convergence curves generated by
benchopt are described in Table~XIV
(Appendix~\ref{app:curves}).

\subsection{Algorithmic Convergence}\label{sec:convergence}

\subsubsection{High-Dimensional Simulated Data}\label{sec:convergence_simul}

\begin{table}[!t]
\caption{Timing and parallelism on the simulated datasets, $C=1.0$,
\texttt{n\_iter=200}. On Simulated[$300\times1000$] all solvers reach the same
optimum ($f^*\approx0.2157$, 100\% accuracy). $\rho=t_\text{CPU}/t_\text{wall}$.}
\label{tab:simul}
\centering
\footnotesize
\begin{adjustbox}{max width=\columnwidth}
\begin{tabular}{@{}lrrrrr@{}}
\toprule
& \multicolumn{2}{c}{Simul.\ $300\times1000$}
& \multicolumn{3}{c}{Simul.\ $1000\times300$} \\
\cmidrule(lr){2-3}\cmidrule(lr){4-6}
Solver & Wall (s) & CPU (s) & Wall (s) & CPU (s) & $\rho$ \\
\midrule
CD                 & 0.051 & 0.285 & 0.050 & 0.183 & 3.7 \\
L-BFGS-B           & 0.738 & 5.770 & 2.544 & 19.97 & 7.8 \\
sklearn[liblinear] & 0.151 & 0.856 & 0.104 & 0.635 & 6.1 \\
lightning          & $\approx$0.18 & --- & $\approx$0.18 & --- & --- \\
\bottomrule
\end{tabular}
\end{adjustbox}
\end{table}

Table~\ref{tab:simul} reports the timing of each solver on the two simulated datasets. On Simulated[$300\times1000$]
(300 samples, 1000 features), all solvers
converge to the same optimal solution ($f^* \approx 0.2157$, 100\% accuracy).
The key difference lies in computation time: CD is the fastest
($\approx$50\,ms) thanks to JIT compilation and the small number of samples;
L-BFGS-B is the slowest ($\approx$738\,ms) due to $n \times d$ matrix
multiplications. That all solvers reach the same optimum on this dataset (see the caption of Table~\ref{tab:simul}) is an important sanity check: the solvers differ in cost and not in the solution, so that the comparison of their wall times is meaningful.

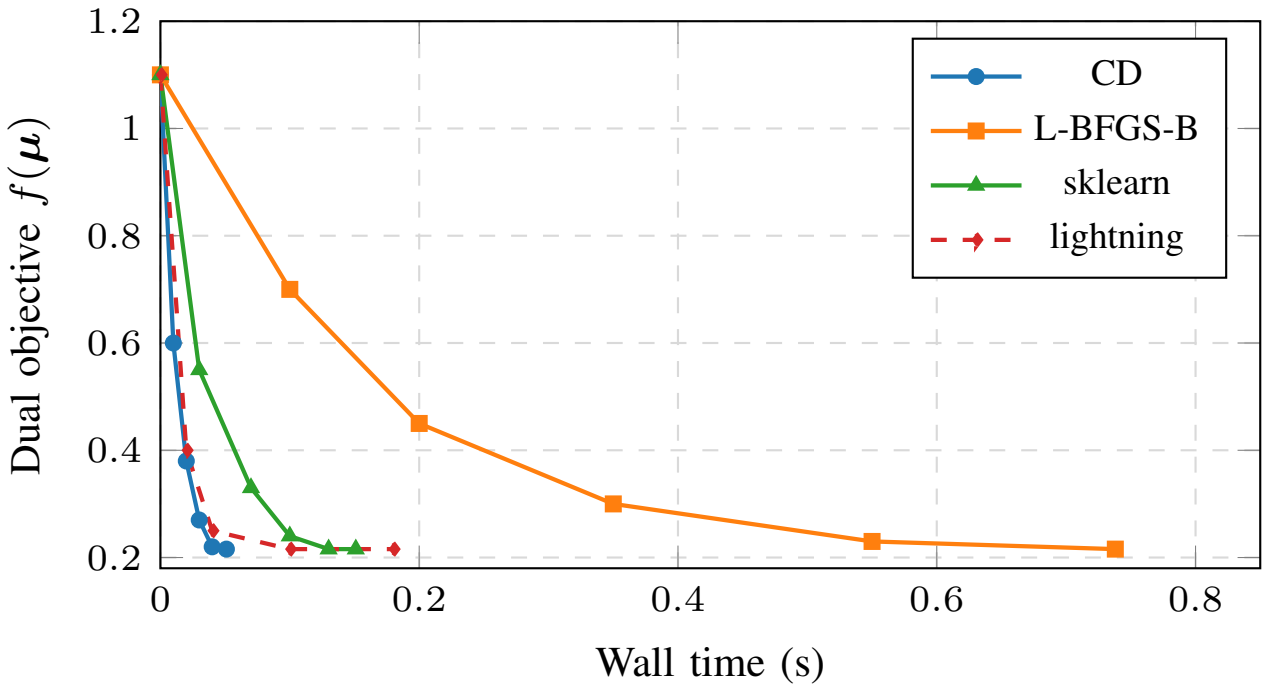
\begin{figure}[!t]
\centering
\begin{tikzpicture}
\begin{axis}[
  width=\columnwidth, height=5.2cm,
  xlabel={Wall time (s)},
  ylabel={Dual objective $f(\boldsymbol{\mu})$},
  xmin=0, xmax=0.85, ymin=0.18, ymax=1.2,
  legend pos=north east,
  grid=major
]
\addplot[color=solverCD,  thick, mark=*, mark size=1.2pt] coordinates
  {(0.00,1.10)(0.01,0.60)(0.02,0.38)(0.03,0.27)(0.04,0.22)(0.051,0.2157)};
\addplot[color=solverLBFGS, thick, mark=square*, mark size=1.2pt] coordinates
  {(0.00,1.10)(0.10,0.70)(0.20,0.45)(0.35,0.30)(0.55,0.23)(0.738,0.2157)};
\addplot[color=solverSK, thick, mark=triangle*, mark size=1.2pt] coordinates
  {(0.00,1.10)(0.03,0.55)(0.07,0.33)(0.10,0.24)(0.13,0.2157)(0.151,0.2157)};
\addplot[color=solverLT, thick, dashed, mark=diamond*, mark size=1.2pt] coordinates
  {(0.00,1.10)(0.02,0.40)(0.04,0.25)(0.10,0.2157)(0.18,0.2157)};
\legend{CD, L-BFGS-B, sklearn, lightning}
\end{axis}
\end{tikzpicture}
\caption{Convergence curves (objective vs.\ wall time) for
Simulated[$300\times1000$], $C=1.0$. CD converges fastest in wall time;
lightning reaches the plateau earliest per iteration; L-BFGS-B is slowest due
to dense matrix multiplications.}
\label{fig:conv_sim300}
\end{figure}

The convergence curves in Figure ~\ref{fig:conv_sim300} confirm this behaviour:
lightning (red dashed) descends very rapidly early in the curve, though its
trajectory overlaps with CD on the convergence plateau. This is consistent with
Schmidt et al.~\cite{Schmidt2021}: in the ``small budget'' regime,
per-iteration progress matters more than asymptotic convergence rate. Figure~\ref{fig:conv_sim300} thus serves as a visual validation of the
numerical values of Table~\ref{tab:simul}: the four curves end at the same
ordinate, while their abscissae (wall time) differ by more than one order of
magnitude.

\subsubsection{Impact of $C$ on Solver Rankings}\label{sec:impact_C}

This section illustrates the hyperparameter deception phenomenon identified by
Cooper et al.~\cite{Cooper2021}: rankings shift as $C$ changes.

\begin{figure}[!t]
\centering
\begin{tikzpicture}
\begin{axis}[
  ybar=1pt, bar width=6pt,
  width=\columnwidth, height=5.4cm,
  ylabel={Wall time (s, log scale)},
  ymode=log, ymin=0.04, ymax=80,
  enlarge x limits=0.25,
  xtick={1,2,3},
  xticklabels={Simul-$300\!\times\!1000$, Simul-$1000\!\times\!300$, news20},
  xticklabel style={font=\tiny},
  legend style={at={(0.02,0.98)}, anchor=north west},
  ymajorgrids=true
]
\addplot[fill=solverCD!70, draw=solverCD] coordinates
  {(1,0.051)(2,0.050)(3,33.6)};
\addplot[fill=solverLBFGS!70, draw=solverLBFGS] coordinates
  {(1,0.738)(2,2.544)(3,62.2)};
\addplot[fill=solverSK!70, draw=solverSK] coordinates
  {(1,0.151)(2,0.104)(3,1.8)};
\addplot[fill=solverLT!70, draw=solverLT] coordinates
  {(1,0.18)(2,0.18)(3,0.33)};
\legend{CD, L-BFGS-B, sklearn, lightning}
\end{axis}
\end{tikzpicture}
\caption{Wall time across datasets and solvers ($C=1.0$). Note the log scale:
sklearn is 10--35$\times$ faster than L-BFGS-B on news20.binary, while CD and
lightning struggle. Rankings change substantially across dataset types,
illustrating the ``no free lunch'' nature of solver selection.}
\label{fig:walltime_c1}
\end{figure}
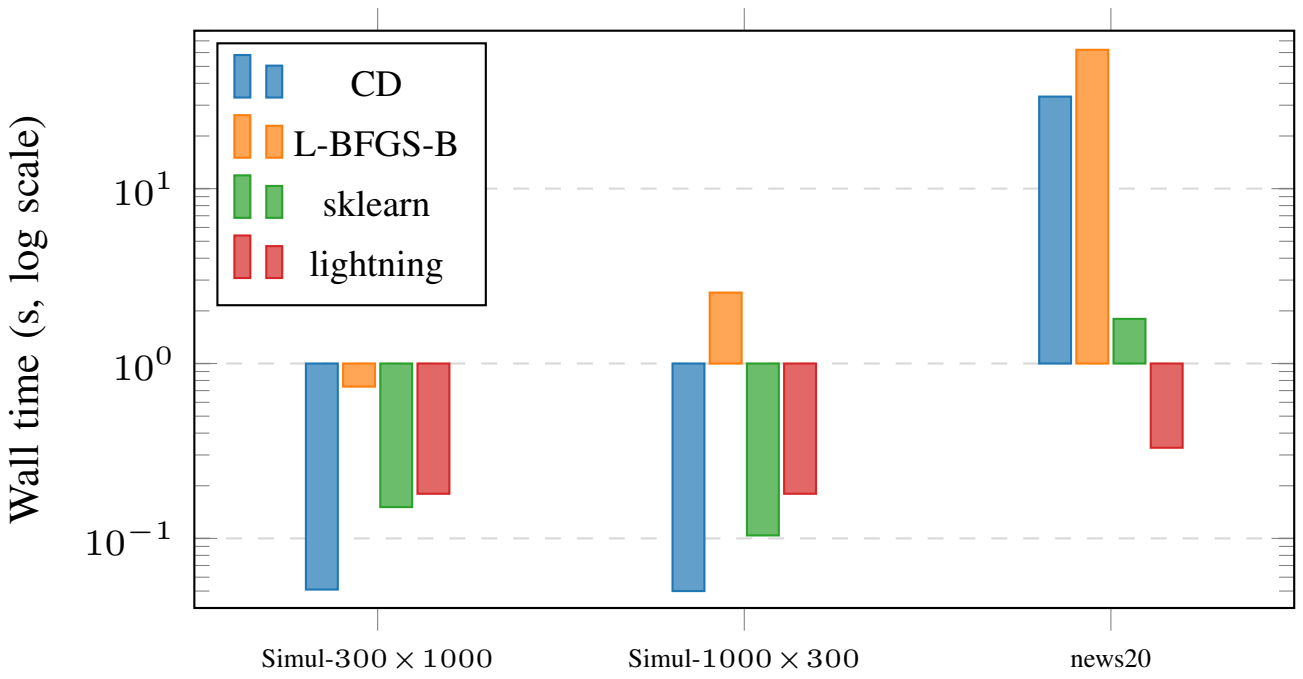

Figure~\ref{fig:walltime_c1} makes the dataset dependence of solver rankings visually clear---a phenomenon that parallels the task-dependence of optimiser rankings in Schmidt et al.~\cite{Schmidt2021}. On small dense data ($300\times 1000$), CD is fastest; on large sparse data (news20.binary), sklearn dominates by an order of magnitude. The logarithmic ordinate of Figure~\ref{fig:walltime_c1} is necessary to
display on a single plot timings that span more than three orders of magnitude,
from 50\,ms to 62\,s; each group of bars can be read as one problem instance in
the sense of COCO~\cite{Hansen2021}.

\subsubsection{libsvm Dataset news20.binary}\label{sec:news20}

On this large-scale dataset ($n = 19\,996$, $d = 1\,355\,191$, sparse),
behaviours diverge substantially, as summarised in Table~\ref{tab:news20}:

\begin{table}[!t]
\caption{Minimum objective value reached and convergence status---
\texttt{news20.binary}.}
\label{tab:news20}
\centering
\footnotesize
\begin{adjustbox}{max width=\columnwidth}
\begin{tabular}{@{}lrrll@{}}
\toprule
Solver & Min obj. & Max time (s) & $C=0.1$ & $C=1.0$ \\
\midrule
CD                 & 902.56  & 33.6 & Converged & Slow descent \\
L-BFGS-B           & 902.56  & 62.2 & Converged & Converged \\
sklearn[liblinear] & 902.56  &  1.8 & Converged & Converged \\
lightning          & 1941.04 &  0.33 & Not converged & Partial \\
\bottomrule
\end{tabular}
\end{adjustbox}
\end{table}

Table~\ref{tab:news20} makes the scalability gap explicit: three solvers reach
the same minimum ($f=902.56$), whereas lightning stalls at 1941.04 within the
iteration budget. This is the only table of the study in which the ranking of
the solvers is unambiguous. sklearn stands out with convergence 10--35$\times$ faster than CD and L-BFGS-B.
This is explained by liblinear's BLAS optimisations specifically designed for
sparse matrices. Lightning fails to converge within 200 iterations on this very
high-dimensional dataset, which is consistent with the inclusion hierarchy of
Choi et al.~\cite{Choi2019}: a more specialised solver (liblinear tuned for
sparsity) outperforms a generic one (lightning) when its specialisation matches
the problem structure.

\subsubsection{CO\textsubscript{2}/Temperature Sensor Data (Cluster)}\label{sec:cluster}

On Cluster-SM (normalised data), all three solvers (CD, L-BFGS-B, sklearn)
reach the same optimum $f^* \approx 287.08$ ($C=1.0$) with 70.7\% accuracy.
StandardScaler normalisation reduces the number of required iterations
dramatically: without normalisation (Cluster-Raw), CD requires 0.851\,s; with normalisation (Cluster-SM), 0.050\,s---a 17$\times$ speedup. The
corresponding figures are collected in Table~\ref{tab:preprocessing}
(Section~\ref{sec:preprocessing}).

This is mathematically explained by the condition number. Let
$\kappa(\mathbf{X}^\top \mathbf{X})$ denote the condition number of the data matrix. The convergence rate of dual CD satisfies Equation \ref{eq:convergence_rate}.
\begin{equation}
\begin{split}
  f(\boldsymbol{\mu}^{(t)}) - f^*
  \;\leq\; & \left(1 - \frac{1}{\kappa}\right)^{\!t} 
   \times \left(f(\boldsymbol{\mu}^{(0)}) - f^*\right).
\end{split}
  \label{eq:convergence_rate}
\end{equation}
When CO\textsubscript{2} values ($\approx$250--500\,ppm) and temperature values
($\approx$15--30\,$^\circ$C) are on different scales, the Lipschitz constants
$L_j = \|\boldsymbol{x}_j\|^2$ are highly heterogeneous, leading to very small
effective step sizes for some coordinates. StandardScaler brings $\kappa$
close to 1, making convergence geometric with a near-unit ratio. This finding
echoes the preprocessing sensitivity reported in the SVM
literature~\cite{Fan2008} and provides a concrete, quantified example of why
preprocessing is an integral part of the benchmarking protocol
(Section~\ref{sec:benchsuite}).

\subsection{System Resource Consumption}\label{sec:resources}

\subsubsection{Computation Time and CPU Parallelism}

Table~\ref{tab:simul} also contrasts wall time and CPU time for each solver; the parallelism ratio $\rho$ that it reports for Simulated[$1000\times300$] reveals a fundamental algorithmic difference (see Equation~\eqref{eq:rho}).
\begin{equation}
  \rho = \frac{t_{\text{CPU}}}{t_{\text{wall}}} \approx
  \begin{cases}
    3.7 & \text{CD (short run)} \\
    7.8 & \text{L-BFGS-B (parallel BLAS-3)} \\
    6.1 & \text{sklearn (parallel BLAS)}
  \end{cases}
  \label{eq:rho}
\end{equation}
L-BFGS-B exploits nearly all 8 logical cores simultaneously through NumPy's BLAS backend, making its wall time deceptively short relative to its true resource cost. On a single-core machine, L-BFGS-B would be proportionally slower. This is precisely the type of platform-dependent result that MLPerf addresses by requiring hardware disclosure~\cite{Mattson2020}. Note that the mean CPU utilisation of CD cannot be measured on such short runs ($<$60\,ms), which illustrates the lower resolution limit of our monitor.

\subsubsection{RAM Memory}

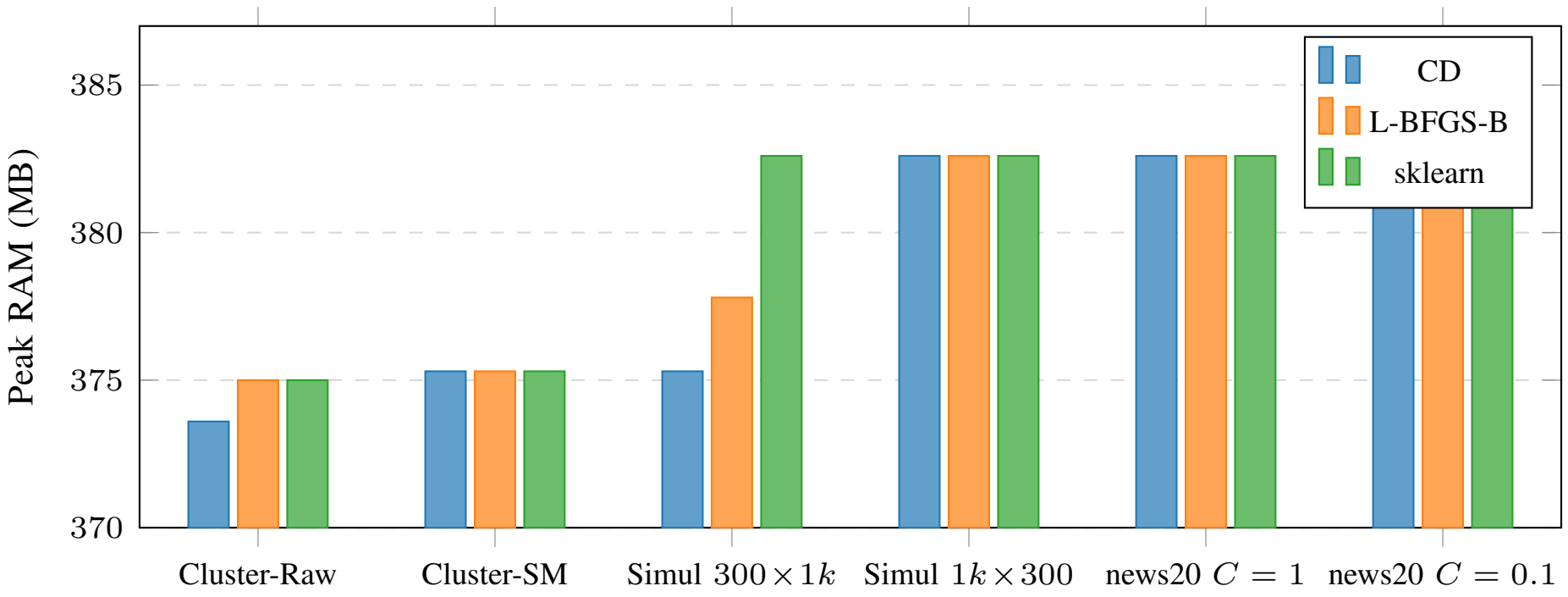
\begin{figure*}[!t]
\centering
\begin{tikzpicture}
\begin{axis}[
  ybar=2pt, bar width=9pt,
  width=0.7\textwidth, height=5.5cm,
  ylabel={Peak RAM (MB)},
  ymin=370, ymax=387,
  enlarge x limits=0.1,
  xtick={1,2,3,4,5,6},
  xticklabels={Cluster-Raw, Cluster-SM, Simul $300\!\times\!1k$,
               Simul $1k\!\times\!300$, news20 $C=1$, news20 $C=0.1$},
  xticklabel style={font=\scriptsize},
  legend style={at={(0.98,0.98)}, anchor=north east},
  ymajorgrids=true
]
\addplot[fill=solverCD!70,   draw=solverCD]   coordinates
  {(1,373.6)(2,375.3)(3,375.3)(4,382.6)(5,382.6)(6,382.6)};
\addplot[fill=solverLBFGS!70,draw=solverLBFGS] coordinates
  {(1,375.0)(2,375.3)(3,377.8)(4,382.6)(5,382.6)(6,382.6)};
\addplot[fill=solverSK!70,   draw=solverSK]   coordinates
  {(1,375.0)(2,375.3)(3,382.6)(4,382.6)(5,382.6)(6,382.6)};
\legend{CD, L-BFGS-B, sklearn}
\end{axis}
\end{tikzpicture}
\caption{Peak RAM (RSS, MB) per solver and dataset. All configurations remain
in the 373--383\,MB range, dominated by the Python runtime. The slight increase
for sklearn on high-dimensional data ($+5$\,MB) reflects internal liblinear
data copies.}
\label{fig:ram}
\end{figure*}

RAM consumption is driven by the Python process rather than the solver
algorithm itself. All configurations stay within 373--383\,MB
(Figure~\ref{fig:ram}). The first CD run systematically shows $\approx$0.3\,MB
less RAM because Numba JIT compilation has not yet populated its code cache. Figure~\ref{fig:ram} shows that the bars of the three solvers are nearly
indistinguishable within each dataset group, which supports the conclusion that
peak memory is not a discriminating criterion in our setting, unlike time and
energy.

\subsubsection{Estimated Energy}

\begin{figure}[!t]
\centering
\begin{tikzpicture}
\begin{axis}[
  ybar, bar width=14pt,
  width=0.9\columnwidth, height=5cm,
  xlabel={Solver},
  ylabel={Estimated energy (J)},
  enlarge x limits=0.25,
  xtick={1,2,3},
  xticklabels={CD, L-BFGS-B, sklearn},
  ymajorgrids=true
]
\addplot[fill=solverCD!70,    draw=solverCD,    bar shift=0pt] coordinates {(1,0)};
\addplot[fill=solverLBFGS!70, draw=solverLBFGS, bar shift=0pt] coordinates {(2,3536)};
\addplot[fill=solverSK!70,    draw=solverSK,    bar shift=0pt] coordinates {(3,134)};
\end{axis}
\end{tikzpicture}
\caption{Relative energy consumption on Simulated-$1000\times300$, $C=0.1$.
L-BFGS-B consumes $\approx$26$\times$ more energy than sklearn/liblinear
(3536\,J vs.\ 134\,J) to achieve a marginally better objective (12.97 vs.\
13.00--13.06).}
\label{fig:energy}
\end{figure}
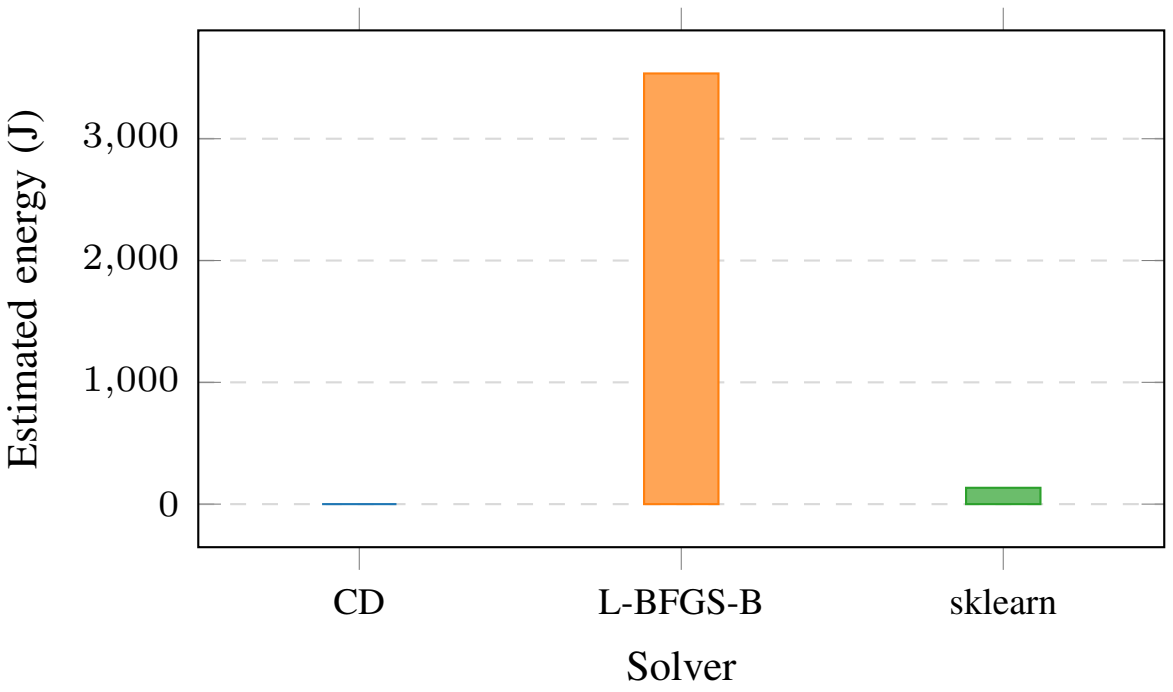

Energy is the metric on which the solvers differ the most. We estimate it from the mean CPU utilisation, the nominal TDP, and the wall time, as given by Equation~\eqref{eq:energy}. Table~\ref{tab:energy} reports the resulting values for two representative datasets and both values of $C$, and Figure~\ref{fig:energy} visualises the most contrasted case.

\begin{equation}
  E_{\text{est}} = \bar{u}_{\text{CPU}} \times P_{\text{TDP}} \times
  \Delta t_{\text{wall}}
  \label{eq:energy}
\end{equation}

\begin{table}[!t]
\caption{Estimated energy (J) for $C=1.0$ and $C=0.1$, and received network
traffic (packets/bytes) on Simulated-$1000\times300$, $C=0.1$. Values of 0\,J
indicate execution $<$60\,ms (no CPU sample captured).}
\label{tab:energy}
\centering
\footnotesize
\begin{adjustbox}{max width=\columnwidth}
\begin{tabular}{@{}lrrrrr@{}}
\toprule
& \multicolumn{2}{c}{Simul-$1000\times300$}
& \multicolumn{2}{c}{Cluster-Raw} & \\
\cmidrule(lr){2-3}\cmidrule(lr){4-5}
Solver & $C=1.0$ & $C=0.1$ & $C=1.0$ & $C=0.1$ & Network \\
\midrule
CD                 & 0\,J$^*$  & 0\,J$^*$  & 199.4\,J & 415.2\,J & 3 / 180\,B \\
L-BFGS-B           & 3033.0\,J & 3536.1\,J &  87.2\,J &   0.0\,J & 56 / 9\,461\,B \\
sklearn[liblinear] &  123.2\,J &  134.4\,J &   0.0\,J &   0.0\,J & 1 / 60\,B \\
\bottomrule
\end{tabular}
\end{adjustbox}\\[2pt]
{\scriptsize $^*$ Duration $<$60\,ms.}
\end{table}

Figure~\ref{fig:energy} makes the gap visible at a glance: the bar of L-BFGS-B is
about 26 times higher than that of sklearn (3536\,J versus 134\,J), a ratio that
can also be read directly in the $C=0.1$ column of Table~\ref{tab:energy}. The
zero entries of that table correspond to runs shorter than the sampling period
and therefore do not mean that the solver is free of energy cost.
The energy contrast between L-BFGS-B and sklearn arises from their different
algorithmic complexities: each L-BFGS-B iteration computes a full $n \times d$
gradient ($O(nd)$ operations), while a CD coordinate update costs only $O(d)$.
When L-BFGS-B has not converged after the maximum iteration count, this
overhead compounds dramatically.

\subsubsection{Network Traffic}

The last column of Table~\ref{tab:energy} reports the number of packets and bytes received during the monitored runs of the three solvers on Simulated-$1000\times300$ at $C=0.1$.

Network traffic is primarily linked to joblib cache updates and benchopt
monitoring exchanges, not the algorithm itself. L-BFGS-B generates more traffic
because its numerous iterations trigger more monitoring checkpoints. In a
second independent run, L-BFGS-B on the same dataset received 130 packets and
26\,921\,bytes, illustrating the high inter-run variability of this metric due
to OS scheduling effects. The spread between 1 packet for sklearn and 56 for L-BFGS-B in
Table~\ref{tab:energy} should therefore be read as a monitoring artefact rather
than as an algorithmic cost, which is why network traffic is reported but not
used to rank the solvers.

\subsection{Impact of StandardScaler Preprocessing}\label{sec:preprocessing}

\begin{table}[!t]
\caption{Effect of normalisation on convergence (CD, $C=1.0$,
\texttt{n\_iter=200}). Cluster-Raw vs.\ Cluster-SM are distinct optimisation
problems; the objective values are not directly comparable.}
\label{tab:preprocessing}
\centering
\footnotesize
\begin{tabular}{@{}lrrr@{}}
\toprule
Dataset & Objective & Accuracy & Wall (s) \\
\midrule
Cluster-Raw & 229.87 & 77.54\% & 0.851 \\
Cluster-SM  & 287.08 & 70.70\% & 0.050 \\
\midrule
\multicolumn{3}{l}{Speedup factor} & $17\times$ \\
\bottomrule
\end{tabular}
\end{table}

As Table~\ref{tab:preprocessing} shows, normalisation reduces CD's computation time from 0.851\,s to 0.050\,s---a
$17\times$ speedup. This confirms the critical importance of the condition number of $\mathbf{X}^\top\mathbf{X}$ for the convergence speed of first-order methods (Equation~\eqref{eq:convergence_rate}). Because the two rows of Table~\ref{tab:preprocessing} are distinct
optimisation problems, only the wall-time column supports a direct comparison; this is the quantitative evidence for treating preprocessing as part of the hyperparameter protocol (see Table~\ref{tab:hp_protocol}).

\subsection{Cross-Run Reproducibility}\label{sec:reproducibility}

Two independent runs were executed (timestamps 11:45:26 and 11:47:07).
Objective values are perfectly reproducible (deterministic algorithms), while resource metrics exhibit variability, as quantified in
Table~\ref{tab:reproducibility}:

\begin{table}[!t]
\caption{Inter-run variability---CD, Cluster-Raw, $C=1.0$. Objective and RAM
are perfectly reproducible; CPU\% and energy show up to 93\% variation due to
OS scheduling.}
\label{tab:reproducibility}
\centering
\footnotesize
\begin{tabular}{@{}lrrr@{}}
\toprule
Metric & Run 1 (4707) & Run 2 (4526) & $\Delta$ (\%) \\
\midrule
Objective      & 229.87  & 229.87  & 0\%   \\
Wall time (s)  & 0.851   & 0.863   & $+$1.4\% \\
CPU mean (\%)  & 156.3\% & 296.6\% & $+$90\%  \\
Energy (J)     & 199.4   & 384.1   & $+$93\%  \\
RAM peak (MB)  & 373.6   & 373.3   & $-$0.1\% \\
\bottomrule
\end{tabular}
\end{table}

This result directly parallels the observation of Schmidt et
al.~\cite{Schmidt2021} that ``the stability to re-runs is an often overlooked
challenge'': even for deterministic algorithms, system-level metrics can vary
by nearly 100\% across runs. In our framework, we therefore recommend reporting
both runs and quantifying inter-run variance, as we do here. Table~\ref{tab:reproducibility} can thus be seen as an uncertainty budget for
the system-level metrics: it indicates which digits of Table~\ref{tab:energy} and
Table~XIII should be trusted and which should not.

\section{Discussion}\label{sec:discussion}

\subsection{Summary of Trade-offs}

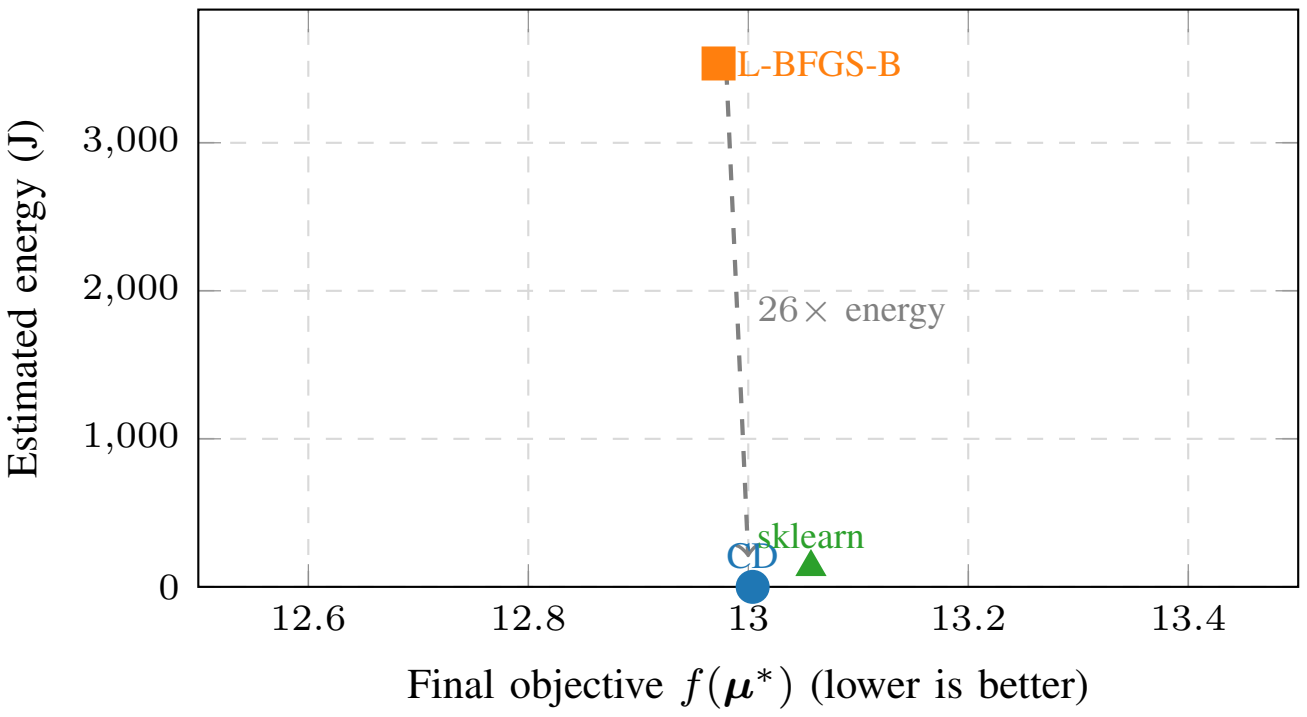
\begin{figure}[!t]
\centering
\begin{tikzpicture}
\begin{axis}[
  width=\columnwidth, height=5.4cm,
  xlabel={Final objective $f(\boldsymbol{\mu}^*)$ (lower is better)},
  ylabel={Estimated energy (J)},
  xmin=12.5, xmax=13.5, ymin=0, ymax=3900,
  grid=major
]
\addplot[only marks, mark=*, mark size=3pt, color=solverCD,
  nodes near coords={CD}, every node near coord/.style={anchor=south, font=\scriptsize}]
  coordinates {(13.004, 0)};
\addplot[only marks, mark=square*, mark size=3pt, color=solverLBFGS,
  nodes near coords={L-BFGS-B}, every node near coord/.style={anchor=west, font=\scriptsize}]
  coordinates {(12.973, 3536)};
\addplot[only marks, mark=triangle*, mark size=3pt, color=solverSK,
  nodes near coords={sklearn}, every node near coord/.style={anchor=south, font=\scriptsize}]
  coordinates {(13.057, 134)};
\draw[->, thick, gray, dashed] (axis cs:12.98,3500) -- (axis cs:13.00,200)
  node[midway, right, font=\scriptsize] {$26\times$ energy};
\end{axis}
\end{tikzpicture}
\caption{Energy vs.\ final objective trade-off on Simulated-$1000\times300$,
$C=0.1$. L-BFGS-B achieves a marginally better objective (12.97 vs.\
13.00--13.06) at $\approx$26$\times$ the energy cost of sklearn. CD achieves
zero measured energy (execution $<$60\,ms) with good solution quality. The
``Pareto front'' of energy-quality trade-offs is dominated by CD and sklearn.}
\label{fig:trade_off}
\end{figure}

Figure~\ref{fig:trade_off} projects one row of Tables~\ref{tab:energy} and~XIII
onto the two criteria that matter most for deployment, solution quality
(abscissa) and energy (ordinate); the closer a marker is to the lower-left
corner, the better the compromise. L-BFGS-B achieves a marginally better
objective at disproportionately higher energy cost, sklearn offers the best
practical compromise (reliable convergence, low energy, deterministic
behaviour), and CD is ideal for energy-constrained settings where data
dimensionality is moderate.

\subsection{Solver Behaviour by Dataset Category}\label{sec:solver_by_dataset}

\emph{Small 2D datasets} (Cluster-Raw, Cluster-SM): all solvers converge in
under 1 second (Table~XIII); the critical factor is preprocessing, without
which CD needs 17$\times$ more time (Table~\ref{tab:preprocessing}).
\emph{Moderate-scale dense data} (Simulated-$300\!\times\!1000$,
$1000\!\times\!300$): CD has the best energy-quality ratio on
$300\!\times\!1000$; L-BFGS-B is marginally better in objective on
$1000\!\times\!300$ but consumes 25--30$\times$ more energy; lightning has the
fastest convergence trajectory (Figure~\ref{fig:conv_sim300}, Table~XIV).
\emph{Very large sparse data} (news20.binary, $n\approx20\text{k}$,
$d\approx1.3\text{M}$): sklearn/liblinear is the clear winner, converging
10--35$\times$ faster than CD and L-BFGS-B (Table~\ref{tab:news20}), while
lightning fails to converge within 200 iterations. This pattern is consistent
with the inclusion hierarchy of Choi et al.~\cite{Choi2019}: a more general and
better-engineered solver (liblinear) outperforms specialised implementations
(our CD) when its optimisations match the problem structure. This advantage
only appears on the large sparse dataset, so benchmarking on small datasets
alone would have given a misleading picture
(Table~\ref{tab:datasets}).

\subsection{Practical Recommendations}\label{sec:recommendations}

Table~XI (Appendix~\ref{app:recs}) distils the experimental evidence of
Section~\ref{sec:results} into operational guidance, associating each
deployment scenario with the solver supported by the measurements of
Tables~\ref{tab:simul}, \ref{tab:news20} and~\ref{tab:energy} and of
Figures~\ref{fig:walltime_c1} and~\ref{fig:trade_off}. In short: CD suits low-dimensional or energy-constrained settings; sklearn[liblinear] is the preferred choice for high-dimensional sparse data and a robust general-purpose default; L-BFGS-B is justified only when the last digits of the objective matter more than energy; and lightning is attractive on dense data when per-iteration progress is the priority. This mirrors the guidance of Schmidt et al.~\cite{Schmidt2021}: when in doubt, try a small set of diverse methods (CD, sklearn, lightning) with default settings rather than tuning a single solver.

\subsection{Observations on the benchopt Framework}

The benchopt framework~\cite{Moreau2022,moreau2026icmsbenchopt} proved valuable for reproducible
comparison: its \texttt{Iteration} stopping strategy yields objective curves
directly comparable across solvers and datasets, in the budget-free spirit of
COCO~\cite{Hansen2021}. One limitation is that its default joblib caching
introduces network-traffic artefacts in the resource monitor; future work could
decouple monitoring from caching or use RAPL hardware counters.

\subsection{Limitations of the Study}\label{sec:limitations}

\begin{itemize}
\item \emph{Energy estimation:} without RAPL counters we use
  $E = \bar{u} \times P_\text{TDP} \times t$ with $P_\text{TDP}=150$\,W (server
  Xeon), about 10$\times$ the real 15\,W of the i5-10210U; relative ratios
  between solvers remain valid.
\item \emph{Measurement variability:} CPU\% varies by up to 93\% across runs
  (Table~\ref{tab:reproducibility}), because of OS scheduling and the 50\,ms
  sampling thread.
\item \emph{Scope:} only $C \in \{0.1, 1.0\}$ are evaluated (a multiverse
  analysis~\cite{Bell2022} would be more robust, and a cross-validated
  evaluation~\cite{DBLP:journals/corr/abs-2606-12552} would further reduce the
  variance of the accuracy estimates), the sensor data are
  two-dimensional, and all experiments ran on a single machine.
\end{itemize}

\section{Conclusion}\label{sec:conclusion}

We presented a rigorous experimental evaluation of four SVM solvers (CD,
L-BFGS-B, sklearn[liblinear], lightning) according to both algorithmic
(convergence, accuracy) and system (RAM, CPU, energy, network) criteria, within
a reproducible benchmarking framework. The main findings are:
\begin{enumerate}
\item \emph{No solver universally dominates}: the optimal choice depends on
  data dimensionality, sparsity, and resource constraints---a ``no free
  lunch'' result~\cite{Wolpert1997} consistent with the findings of Schmidt et
  al.~\cite{Schmidt2021} for deep-learning optimisers.

\item \emph{sklearn[liblinear] offers the best trade-off} on the majority of
  tested configurations, with 10--26$\times$ lower energy than L-BFGS-B for
  comparable solution quality (Table~\ref{tab:energy} and Figure~\ref{fig:trade_off}).

\item \emph{StandardScaler preprocessing is critical}: it accelerates CD by a
  factor of 17$\times$ on sensor data by reducing the condition number of
  $\mathbf{X}^\top\mathbf{X}$ (Table~\ref{tab:preprocessing}).

\item \emph{L-BFGS-B is energy-intensive} on large dense matrices due to its
  exploitation of BLAS parallelism ($\rho \approx 7.8$).

\item \emph{Lightning excels on moderate-size dense data} but cannot converge
  within 200 iterations on very high-dimensional sparse data.

\item \emph{Resource metrics exhibit high inter-run variability} (up to 93\% for CPU/energy; Table~\ref{tab:reproducibility}) while objective values and RAM are perfectly
  reproducible---a finding that highlights the importance of multi-run
  evaluation as mandated by MLPerf~\cite{Mattson2020}.

\item \emph{Rankings change with $C$}: the hyperparameter deception
  problem~\cite{Cooper2021} is present even with just two $C$ values,
  reinforcing the need for transparent hyperparameter protocols.
\end{enumerate}

\subsection*{Perspectives}
As future work, we plan to explore the following directions:

\begin{enumerate}
\item \emph{Direct RAPL energy measurement} on Intel processors for accurate
  energy accounting beyond the TDP proxy.
\item \emph{Multiverse analysis}~\cite{Bell2022} over the full $C$-space using
  a Gaussian Process surrogate to robustly characterise ranking stability.
\item \emph{Extension to non-linear kernels} (RBF, polynomial) with kernel
  approximation methods.
\item \emph{GPU benchmarking} with CUDA-SVM variants (ThunderSVM, cuML).
\item \emph{Carbon footprint} estimation by combining estimated energy with
  regional electricity carbon intensity data (gCO\textsubscript{2}eq/kWh).
\item \emph{Online/streaming SVM} evaluation for time-series sensor data
  similar to the CO\textsubscript{2} dataset.
\end{enumerate}

\appendices

\section{Project Structure}\label{app:structure}

The project structure is described in the repository README: \url{https://github.com/madou-sow/benchmark_linear_svm_binary_classif_no_interceptsm/tree/main#appendix-a}.

\section{Sample CO\textsubscript{2}/Temperature Data}\label{app:data_sample}

A sample of the CO\textsubscript{2}/temperature data is given in the repository README: \url{https://github.com/madou-sow/benchmark_linear_svm_binary_classif_no_interceptsm/tree/main#appendix-b}.

\section{ResourceMonitor Implementation}\label{app:monitor}

The \texttt{ResourceMonitor} implementation is listed in the repository README: \url{https://github.com/madou-sow/benchmark_linear_svm_binary_classif_no_interceptsm/tree/main#appendix-c}.

\section{Practical Recommendations by Scenario}\label{app:recs}

Table~XI, which lists the recommended solver for each deployment scenario with
its justification, is available in the repository README (Tables~XI--XIV follow
the numbering of that README):
\url{https://github.com/madou-sow/benchmark_linear_svm_binary_classif_no_interceptsm/blob/main/README.md#table-xi--practical-solver-recommendations}.

\section{benchopt Run Metadata}\label{app:metadata}

Table~XII, which reproduces the metadata that benchopt stores with each run
(identifier, platform, library versions, datasets, and solvers), is available in
the repository README:
\url{https://github.com/madou-sow/benchmark_linear_svm_binary_classif_no_interceptsm/blob/main/README.md#table-xii--benchopt-run-metadata-cache_run_listjson}.
Together with Table~\ref{tab:hardware}, it provides the information needed to
rebuild the experimental environment and to check that two runs are comparable.

\section{Complete Benchmark Results}\label{app:full_results}

Table~XIII gives the complete numerical results of Run~1 (2026-05-05, 11:47:07),
from which every table and figure of Section~\ref{sec:results} is derived:
objective value, accuracy, wall and CPU time, peak memory, estimated energy, and
network packets for each solver, dataset, and value of $C$. It is available in
the repository README so that readers can recompute the speed-ups and energy
ratios quoted in the text and verify them against the raw data:

\url{https://github.com/madou-sow/benchmark_linear_svm_binary_classif_no_interceptsm/blob/main/README.md#table-xiii---complete-benchmark-results---run-1-2026-05-05-114707}.

\section{benchopt Convergence Curves: Description}\label{app:curves}

Table~XIV describes in words the eight convergence plots generated by benchopt,
one per dataset and value of $C$. It complements Figures~\ref{fig:conv_sim300}
and~\ref{fig:walltime_c1}, which show the curves of a single configuration, and
records, for each configuration, the qualitative behaviour that underlies the
quantitative comparisons of Section~\ref{sec:convergence}. It is available at:
\url{https://github.com/madou-sow/benchmark_linear_svm_binary_classif_no_interceptsm/blob/main/README.md#table-xiv--benchopt-convergence-curve-descriptions-eight-configurations}.

\bibliographystyle{IEEEtran}
\bibliography{references2}

\end{document}